\documentclass[reprint,amsmath,amssymb,aps,superscriptaddress,nofootinbib,prd]{revtex4-1}

\usepackage[utf8]{inputenc}
\usepackage[T1]{fontenc}

\usepackage{tgtermes}
\usepackage{newtxmath}
\usepackage{microtype}

\usepackage{mathtools}
\usepackage{bm}

\usepackage{graphicx}
\usepackage{rotating}

\usepackage{dcolumn}
\usepackage{booktabs}
\usepackage{siunitx}
\usepackage[normalem]{ulem}
\usepackage[svgnames]{xcolor}
\usepackage{appendix}
\usepackage{orcidlink}
\usepackage{comment}

\usepackage{tikz}
\usetikzlibrary{arrows.meta,calc}

\newcommand{\Trt}{t_{\mathrm{ret}}}

\usepackage{mathrsfs}
\definecolor{accent}{RGB}{135,105,175}
\definecolor{revisionblue}{RGB}{70,165,220}

\usepackage{hyperref}

\hypersetup{
    colorlinks = true,
    linkcolor  = accent,
    citecolor  = accent,
    urlcolor   = accent
}

\begin{document}

\title{Thermal aspects of quantum fields in a conical cylindrical shell}

\author{Leonardo G. Barbosa \orcidlink{0009-0007-3468-3718}}
\email{leonardo.barbosa@posgrad.ufsc.br}
\affiliation{{Departamento de Física, CFM, Universidade Federal de Santa Catarina\\C.P. 476, CEP 88.040-900, Florianópolis, SC, Brazil}}

\author{Victor Hugo M. Ramos \orcidlink{0000-0002-1763-8663}}
\email{vhmramos@unicamp.br}
\affiliation{{Instituto de F\'isica Gleb Wataghin, Universidade Estadual de Campinas\\13083-859 Campinas, S\~ao Paulo, Brazil}}

\author{João Paulo M. Pitelli \orcidlink{0000-0002-5728-5014}}
\email{pitelli@unicamp.br}
\affiliation{{Departamento de Matemática Aplicada, Universidade Estadual de Campinas\\13083-859 Campinas, São Paulo, Brazil}}

\author{Ricardo A. Mosna \orcidlink{0000-0002-1736-1297}}
\email{mosna@unicamp.br}
\affiliation{{Instituto de F\'isica Gleb Wataghin, Universidade Estadual de Campinas\\13083-859 Campinas, S\~ao Paulo, Brazil}}

\begin{abstract}

We study a massless, minimally coupled scalar field in thermal
equilibrium in a cylindrical-shell spacetime with a Minkowski
interior and a conical exterior, bounded by an outer Dirichlet
surface. We evaluate the response of a static Unruh--DeWitt
detector, the thermal vacuum polarization, and the thermal
energy--momentum tensor inside the shell. For the configurations
considered, the thermal geometric contrast of the detector
increases with temperature, whereas the relative contrast of
the total responses has an intermediate-temperature maximum
and approaches a finite high-temperature limit. At the symmetry
axis, the thermal contrasts in the detector response and vacuum
polarization become linear in temperature. For interaction
durations shorter than the light round-trip time to the shell,
we relate their slopes through a factor determined by the detector
gap and switching function. The geometric coefficient is given
by the regular relative static Green function. We also relate
spectral moments of the thermal response to the polarization
and a local combination of energy density and pressures. These
relations connect complementary manifestations of the exterior
geometry in local thermal observables.
\end{abstract}

\maketitle

\section{Introduction}\label{Introduction}

The Unruh--DeWitt (UDW) detector provides an operational framework for probing quantum fields through the response of a localized system coupled to a field along its trajectory~\cite{unruh,louko}. Beyond its original application to acceleration-induced radiation, this model has been used to investigate the sensitivity of quantum observables to global properties of spacetime. In particular, detectors operating in locally flat regions can distinguish different global geometries~\cite{mann,Keith2016}. Ng, Mann, and Mart\'in-Mart\'inez~\cite{Keith2016} demonstrated this sensitivity inside a spherical shell using Gaussian switching. Cong et al.~\cite{mann} subsequently established the effect with compactly supported switching for interaction durations shorter than the light round-trip time to the relevant matter distribution.

A particularly interesting setting is provided by a thin cylindrical shell whose interior is flat Minkowski spacetime, while the exterior carries a conical deficit. Unlike the idealized cosmic string spacetime, the symmetry axis is regular and the conicity is confined to the region outside the shell. {Vacuum polarization in ideal cosmic-string geometries was analyzed in the classic works of Linet and Frolov and Serebriany~\cite{Linet1987,FrolovSerebriany1987}, while boundary-induced field fluctuations and stresses for a cylindrical shell in a cosmic-string spacetime were studied by Bezerra de Mello et al.~\cite{BezerraMello2006}.} In this geometry, Cong et al.~\cite{cong} showed that a UDW detector located inside the shell can distinguish different exterior deficit angles even when the interaction duration is shorter than the light round-trip time between the detector and the shell. More recently, da Silva and Pitelli~\cite{pitelli} demonstrated that the detector response also depends on the matching conditions imposed on the scalar field at the shell, revealing a combined sensitivity to the exterior conicity and the field dynamics at the interface.

Thermal states introduce an additional element to this picture, since the occupation of field modes depends on their frequencies and, consequently, on the global geometry. Finite-temperature effects on the energy–momentum tensor have been investigated in cosmic string spacetimes~\cite{pinzul} {and near reflecting boundaries~\cite{DeLorenciGomesMoreira2015}}, while the interplay between thermal fluctuations, boundary conditions, and the response of particle detectors has been explored in global monopole backgrounds~\cite{campos}. {Vacuum-polarization effects of a global-monopole defect also persist in black-hole backgrounds~\cite{Barbosa2026}.} These studies illustrate how temperature and geometric properties can jointly influence local quantum observables. In the cylindrical-shell geometry, a natural question is how thermal excitations modify the detector's sensitivity to the exterior conicity and how this behavior relates to other local observables, such as the vacuum polarization and the energy–momentum tensor.

In this work, we extend the analysis of quantum fields in the cylindrical-shell geometry to finite temperature. We consider a massless and minimally coupled scalar field satisfying matching conditions at the shell and a Dirichlet boundary condition at a second, concentric cylinder. Using the thermal Wightman function, we investigate how temperature modifies the response of a UDW detector located in the flat interior. For the configurations considered, the thermal geometric contrast increases with temperature, whereas the relative contrast exhibits a maximum at an intermediate temperature before decreasing. {At high temperature, using the Matsubara representation developed in Appendix~\ref{app:highT},} we relate the linear growth of the thermal detector contrast to that of the vacuum-polarization contrast at the axis. We also evaluate the thermal energy density and principal pressures. Following the response-moment approach of Davies and Ottewill~\cite{DaviesOttewill2002}, we relate the zeroth and second gap moments to the thermal field fluctuation and the combination $E+\tau_T/2$, where $E$ is the thermal energy density and $\tau_T$ is the thermal trace of the energy--momentum tensor. These relations provide a common interpretation of the geometric dependence of the three quantities.

The paper is organized as follows. In Sec.~\ref{sec:spacetime}, we describe the cylindrical-shell spacetime. In Secs.~\ref{sec:field} and~\ref{sec:wightman}, we quantize the scalar field and construct the finite-temperature Wightman function. Section~\ref{sec:detector} is devoted to the response of the UDW detector and its dependence on temperature and conicity. In Secs.~\ref{sec:polarization} and~\ref{sec:stress}, we derive the thermal contributions to the vacuum polarization and the energy–momentum tensor, respectively. Section~\ref{Conclusions} contains our conclusions, {while Appendix~\ref{app:highT} gives a controlled derivation of the high-temperature limits used in Secs.~\ref{sec:detector} and~\ref{sec:polarization}.}

\section{Cylinder spacetime}\label{sec:spacetime}

We consider a spacetime consisting of two locally flat regions separated by an infinitely long, thin cylindrical shell~\cite{cong}. The interior of the shell is Minkowski spacetime, while the exterior region carries a conical deficit. Using cylindrical coordinates, the metric inside the shell is given by
\begin{equation}
ds^2=-dt^2+dz^2+d\rho_-^2+\rho_-^2d\phi^2,
\qquad 0\leq\rho_-\leq R_1,
\end{equation}
where \(R_1\) is the proper radius of the shell and \(\phi\in[0,2\pi)\).

Outside the shell, the spacetime is described by the locally flat conical metric{\footnote{The outer coordinate radius is written as \(cR_2\) so that its proper circumference is \(2\pi(cR_2)/c=2\pi R_2\); thus \(R_2\) is the circumferential radius.}}
\begin{equation}
ds^2=-dt^2+dz^2+d\rho_+^2+\frac{\rho_+^2}{c^2}d\phi^2,
\qquad cR_1\leq\rho_+\leq cR_2,
\end{equation}
{where \(c\geq1\) characterizes the conicity of the exterior region, with angular deficit \(2\pi(1-1/c)\). The case \(c=1\) corresponds to the absence of a conical deficit.} The two regions are joined at the cylindrical shell, located at \(\rho_-=R_1\) and \(\rho_+=cR_1\), where the induced metrics coincide,
\begin{equation}
ds_\Sigma^2=-dt^2+dz^2+R_1^2d\phi^2.
\end{equation}
For \(c>1\), the discontinuity in the extrinsic curvature accounts for the energy–momentum concentrated on the shell.

Although the interior metric is independent of \(c\), so that local measurements of the geometry inside the shell cannot reveal the exterior conicity, quantum fields defined on the entire spacetime may retain information about it. We impose a Dirichlet boundary condition on the scalar field at a second, concentric cylindrical surface located at \(\rho_+=cR_2\), with \(R_2>R_1\). {The proper radial distance from the shell to the outer boundary is \(c(R_2-R_1)\).} Thus, keeping \(R_1\) and \(R_2\) fixed while varying \(c\) preserves the circumferences of both cylinders, but changes their proper radial separation. The outer boundary defines a reflecting cavity and discretizes the radial mode spectrum.

\begin{figure}[t]
\centering
\includegraphics[width=\columnwidth]{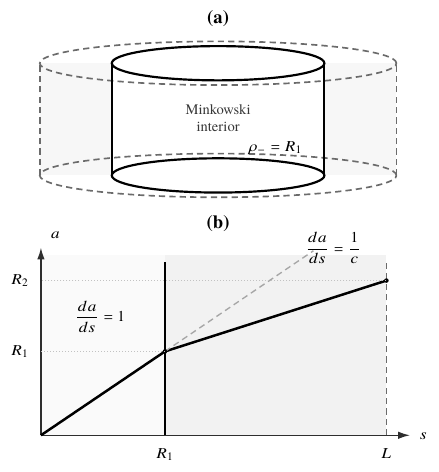}
\caption{{Geometry of the cylindrical-shell spacetime. (a) Schematic coaxial cavity: the solid cylinder is the shell and the dashed cylinder is the outer Dirichlet wall; the interior is locally Minkowski. (b) Circumferential radius $a=C/(2\pi)$ as a function of proper radial distance $s$. The shell is at $s=R_1$, while the outer wall is at $s=L=R_1+c(R_2-R_1)$ with $a=R_2$. The interior has $da/ds=1$; the conical exterior has $da/ds=1/c$. The light dashed line shows the flat ($c=1$) continuation.}}
\label{fig:spacetime}
\end{figure}

{The cylindrical cavity and the corresponding radial geometry are summarized in Fig.~\ref{fig:spacetime}.}

\section{Massless scalar field and canonical quantization}\label{sec:field}

We consider a real, massless, minimally coupled scalar field propagating in the cylindrical-shell spacetime described in Sec.~\ref{sec:spacetime}. The field satisfies the Klein–Gordon equation
\begin{equation}
\Box\Psi\equiv\frac{1}{\sqrt{-g}}\partial_\mu
\left(\sqrt{-g}\,g^{\mu\nu}\partial_\nu\Psi\right)=0.
\end{equation}
Since the spacetime is static and invariant under translations along \(z\) and rotations in \(\phi\), the positive-frequency modes can be written as
\begin{equation}
\Psi_{kmq}(x)=N_{kmq}e^{-i\omega t}e^{ikz}e^{im\phi}\psi_{mq}(\rho),
\end{equation}
where \(\omega^2=k^2+q^2\), \(k\in\mathbb R\), \(m\in\mathbb Z\), and \(q>0\) is the radial separation constant, whose allowed values will be determined by the boundary condition. The normalization constant \(N_{kmq}\) will be fixed by the Klein–Gordon inner product.

Inside the shell (\(0\leq\rho_-<R_1\)), the radial equation reduces to the Bessel equation of order \(|m|\). Requiring regularity at the symmetry axis \(\rho_-=0\) selects the Bessel function of the first kind,
\begin{equation}
\psi_{mq}(\rho_-)=J_{|m|}(q\rho_-).
\end{equation}
The overall multiplicative constant has been absorbed into the normalization factor \(N_{kmq}\).
In the exterior region (\(cR_1\leq\rho_+\leq cR_2\)), the conical geometry modifies the angular part of the radial equation, which becomes a Bessel equation of order \(|cm|\). The general solution is therefore
\begin{equation}
\psi_{mq}(\rho_+)=c_1J_{|cm|}(q\rho_+)+c_2Y_{|cm|}(q\rho_+),
\end{equation}
where the coefficients \(c_1\) and \(c_2\) are determined by the matching conditions at the shell.

For the minimally coupled scalar field, in the absence of an additional interaction localized on the shell, we require continuity of the field and its normal derivative across the interface. Explicitly, at \(\rho_-=R_1\) and \(\rho_+=cR_1\), these conditions read
\begin{equation}
\begin{aligned}
\psi_{mq}(R_1)&=\psi_{mq}(cR_1),\\
\left.\frac{d\psi_{mq}}{d\rho_-}\right|_{R_1}
&=
\left.\frac{d\psi_{mq}}{d\rho_+}\right|_{cR_1}.
\end{aligned}
\end{equation}
Using the radial solutions in the interior and exterior regions, the matching conditions determine the coefficients \(c_1\) and \(c_2\):
\begin{equation}
\begin{aligned}
c_1=\frac{\pi qcR_1}{2}\Big[
&J_{|m|}(qR_1)Y_{|cm|-1}(qcR_1)\\
&-J_{|m|-1}(qR_1)Y_{|cm|}(qcR_1)
\Big],
\end{aligned}
\end{equation}
\begin{equation}
\begin{aligned}
c_2=\frac{\pi qcR_1}{2}\Big[
&J_{|m|-1}(qR_1)J_{|cm|}(qcR_1)\\
&-J_{|m|}(qR_1)J_{|cm|-1}(qcR_1)
\Big].
\end{aligned}
\end{equation}

At the outer cylindrical boundary, located at \(\rho_+=cR_2\), we impose the Dirichlet condition \(\psi_{mq}(cR_2)=0\), which leads to
\begin{equation}
c_1J_{|cm|}(qcR_2)+c_2Y_{|cm|}(qcR_2)=0.
\end{equation}
This condition determines a discrete set of positive radial eigenvalues \(q=q_{mn}(c)\), with \(n=1,2,\ldots\), for each angular quantum number \(m\). These eigenvalues depend on the conicity through the matching coefficients and the exterior radial solutions. In the limit \(c=1\), the spectrum reduces to \(q_{mn}=j_{|m|,n}/R_2\), where \(j_{|m|,n}\) denotes the \(n\)-th positive zero of \(J_{|m|}\).

The modes are normalized with respect to the conserved Klein–Gordon inner product,
\begin{equation}
(u,v)_{\mathrm{KG}}=
i\int_{\Sigma_t}d\Sigma\,n^\mu
\left(u^*\nabla_\mu v-v\nabla_\mu u^*\right),
\end{equation}
where \(\Sigma_t\) is a constant-time hypersurface and \(n^\mu\) is its future-directed unit normal. The matching conditions ensure continuity of the Klein–Gordon flux across the shell, while the Dirichlet condition makes the flux vanish at the outer boundary. Imposing the standard orthonormality relations yields
\begin{equation}
N_{kmq}=\frac{1}{2\pi\sqrt{2\omega}\,\|\psi_{mq}\|},   
\end{equation}
where the radial norm is given by
\begin{equation}
\begin{aligned}
\|\psi_{mq}\|^2
={}&\int_0^{R_1}
J_{|m|}^2(q\rho_-)\,\rho_-\,d\rho_-
\\
&+\int_{cR_1}^{cR_2}
\left[
c_1J_{|cm|}(q\rho_+)
+c_2Y_{|cm|}(q\rho_+)
\right]^2
\\
&\qquad\times\frac{\rho_+}{c}\,d\rho_+,
\end{aligned}
\end{equation}
The factor \(1/c\) in the second integral arises from the spatial volume element of the exterior metric. The field operator is expanded in the normalized modes as
\begin{equation}
\hat\psi(x)=\sum_{m,n}\int_{-\infty}^{\infty}dk\,
\left[\hat a_{kmn}\Psi_{kmn}(x)
+\hat a_{kmn}^{\dagger}\Psi_{kmn}^{*}(x)\right],
\label{eq:revised-field-expansion}
\end{equation}
{where $\Psi_{kmn}=\Psi_{kmq_{mn}}$ and $\psi_{mn}=\psi_{m q_{mn}}$.} The nonvanishing mode
commutators are
\begin{equation}
[\hat a_{kmn},\hat a_{k'm'n'}^{\dagger}]
=\delta(k-k')\delta_{mm'}\delta_{nn'},
\label{eq:revised-mode-CCR}
\end{equation}
and the static vacuum satisfies $\hat a_{kmn}|0\rangle=0$.

\section{Thermal Wightman function}\label{sec:wightman}

We now consider the scalar field in a thermal equilibrium state at inverse temperature \(\beta=1/T\), defined with respect to the static time translations generated by the Killing vector \(\partial_t\). Since \(g_{tt}=-1\) in both regions, \(T\) also corresponds to the local temperature measured by static observers. The finite-temperature Wightman function is defined as
\begin{equation}
W_\beta(x,x')=
\langle\hat{\psi}(x)\hat{\psi}(x')\rangle_\beta,
\end{equation}
where \(\langle\cdot\rangle_\beta\) denotes the expectation value in the thermal state.

{
Using the normalized positive-frequency modes \(\Psi_{kmn}(x)=\Psi_{kmq_{mn}}(x)\) obtained in Sec. \ref{sec:field}, the thermal Wightman function can be expressed as
\begin{equation}
\begin{aligned}
W_\beta(x,x')={}&
\sum_{m,n}\int_{-\infty}^{\infty}dk\,
\Big[
(1+n_\beta(\omega_{kmn}))\,
\Psi_{kmn}(x)\Psi_{kmn}^{*}(x')
\\
&\qquad\qquad
+n_\beta(\omega_{kmn})\,
\Psi_{kmn}^{*}(x)\Psi_{kmn}(x')
\Big],
\end{aligned}
\end{equation}
where
\begin{equation}
n_\beta(\omega)=\frac{1}{e^{\beta\omega}-1}
\end{equation}
is the Bose--Einstein distribution and \(\omega_{kmn}=\sqrt{k^2+q_{mn}^2}\). The factor \(1+n_\beta\) contains both the vacuum and thermal contributions, while the second term arises entirely from thermal excitations. In the zero-temperature limit, \(n_\beta\to0\), the usual vacuum Wightman function is recovered.
}

Since all observables of interest are evaluated inside the shell, we now restrict the Wightman function to \(0\leq\rho,\rho'<R_1\). Substituting the interior radial modes into the previous expression and reindexing \(k\to-k\) and \(m\to-m\) in the second term, we obtain
\begin{equation}
\begin{aligned}
W_\beta(x,x')={}&
\sum_{m,n}\int_{-\infty}^{\infty}
\frac{dk}{8\pi^2\omega_{kmn}\|\psi_{mn}\|^2}
\\
&\times J_{|m|}(q_{mn}\rho)J_{|m|}(q_{mn}\rho')
 e^{ik(z-z')+im(\phi-\phi')}
\\
&\times\Big[
(1+n_\beta(\omega_{kmn}))e^{-i\omega_{kmn}(t-t')}
\\
&\qquad
+n_\beta(\omega_{kmn})e^{i\omega_{kmn}(t-t')}
\Big].
\end{aligned}
\end{equation}
where \(\omega_{kmn}=\sqrt{k^2+q_{mn}^2}\). The reindexing is allowed because the radial spectrum and normalization are invariant under \(m\to-m\), while the frequency is invariant under \(k\to-k\). Writing $s=t-t'$ and denoting the spatial arguments by $\mathbf{x}$ and $\mathbf{x}'$, the full two-point function obeys the Kubo--Martin--Schwinger (KMS) boundary condition~{\cite{Sanders2013,FullingRuijsenaars1987}},
\begin{equation}
W_\beta(s-i\beta;\mathbf{x},\mathbf{x}')
=W_\beta(-s;\mathbf{x}',\mathbf{x}),
\label{eq:wightman-kms}
\end{equation}
which follows mode by mode from $(1+n_\beta)e^{-\beta\omega}=n_\beta$ and $n_\beta e^{\beta\omega}=1+n_\beta$. The zero-temperature contribution to the Wightman function is understood with the usual $i\epsilon$ prescription, $t-t'\to t-t'-i\epsilon$, with $\epsilon\to 0^+$. The thermal correction, on the other hand, is smooth in the coincidence limit at points strictly inside the shell.

The dependence on the conicity parameter \(c\) enters the interior Wightman function through both the discrete radial eigenvalues \(q_{mn}(c)\) and the normalization factors \(\|\psi_{mn}\|^2\). In particular, the conicity affects the mode frequencies and their thermal occupation numbers, even though the interior geometry is flat. To isolate the temperature-dependent contribution, we define
\begin{equation}
\Delta_T W_{\beta,c}(x,x')
\equiv W_{\beta,c}(x,x')-W_{\infty,c}(x,x'),
\end{equation}
where \(W_{\infty,c}\) denotes the zero-temperature Wightman function in the same geometry, with the same matching and boundary conditions. This difference has a finite coincidence limit at points strictly inside the shell and will be used to evaluate the thermal contributions to the observables considered below.

\section{Detector response}\label{sec:detector}

We probe the field with an Unruh--DeWitt detector following the static
trajectory $x(\tau)=(\tau,\rho_d,z_d,\phi_d)$, where
$0\leq\rho_d<R_1$ and $t=\tau$. The detector has ground and excited states $|0\rangle_D$ and
$|1\rangle_D$, separated by an energy gap $\Omega>0$, and couples
to the field through
\begin{equation}
\hat H_I(\tau)
=\lambda\chi(\tau)
\left(e^{i\Omega\tau}\sigma^++e^{-i\Omega\tau}\sigma^-\right)
\hat\psi(x(\tau)),
\label{eq:secV-interaction}
\end{equation}
where $\lambda$ is the coupling constant, $\sigma^\pm$ are the
raising and lowering operators, and $\chi$ specifies the time
dependence of the interaction.

We assume that the detector is initially in its ground state and
uncorrelated with the field, which is prepared in the thermal state
described in Sec.~IV. To leading nonvanishing order, its excitation
probability is
$P_{\beta,c}=\lambda^2\mathcal F_{\beta,c}(\Omega)
+O(\lambda^4)$, with
\begin{equation}
\begin{aligned}
\mathcal F_{\beta,c}(\Omega)
={}&\int_{-\infty}^{\infty}d\tau
\int_{-\infty}^{\infty}d\tau'\,
\chi(\tau)\chi(\tau')
\\
&\times e^{-i\Omega(\tau-\tau')}
W_{\beta,c}(x(\tau),x(\tau')).
\end{aligned}
\label{eq:secV-response}
\end{equation}
This convention gives excitation for $\Omega>0$. Evaluating the
response at $\Omega<0$ instead describes de-excitation of an
initially excited detector with level spacing $|\Omega|$; see, e.g.,
Ref.~\cite{louko}. The probability is interpreted
in the perturbative regime $\lambda^2\mathcal F_{\beta,c}\ll1$.

For the plots below, we use the real, compactly supported
switching function employed in Ref.~\cite{mann},
\begin{equation}
\chi(\tau)=
\begin{cases}
\cos^4(\pi\tau/d),&|\tau|\leq d/2,\\
0,&|\tau|>d/2,
\end{cases}
\label{eq:secV-switching}
\end{equation}
where $d>0$ is the total interaction duration. The switching function
and all detector parameters are kept identical when comparing
different conicities.

Along the static trajectory, the spatial phases in the Wightman
function are unity and its time dependence is through
$\tau-\tau'$. Defining
\begin{equation}
\hat\chi(y)=\frac{1}{\sqrt{2\pi}}
\int_{-\infty}^{\infty}d\tau\,\chi(\tau)e^{-iy\tau},
\label{eq:secV-Fourier}
\end{equation}
the response takes the form
\begin{equation}
\begin{aligned}
\mathcal F_{\beta,c}(\Omega)
={}&\sum_{m,n}
\frac{J_{|m|}^2(q_{mn}\rho_d)}{\|\psi_{mn}\|^2}
\int_{-\infty}^{\infty}\frac{dk}{4\pi\omega_{kmn}}
\\
&\times\Big[
\big(1+n_\beta(\omega_{kmn})\big)
|\hat\chi(\Omega+\omega_{kmn})|^2
\\
&\hspace{14mm}
+n_\beta(\omega_{kmn})
|\hat\chi(\Omega-\omega_{kmn})|^2
\Big],
\end{aligned}
\label{eq:secV-spectral-response}
\end{equation}
where $\omega_{kmn}=\sqrt{k^2+q_{mn}^2}$ and
$q_{mn}=q_{mn}(c)$; the radial norms also depend on $c$.
The Bose--Einstein factor $n_\beta$ is the one defined in Sec.~IV.

At fixed geometry and switching, the thermal correction is
$\Delta_T\mathcal F_{\beta,c}
=\mathcal F_{\beta,c}-\mathcal F_{\infty,c}$, where
$\mathcal F_{\infty,c}$ is the zero-temperature response.
Equivalently, it is obtained by replacing $W_{\beta,c}$ with
$\Delta_TW_{\beta,c}$ in Eq.~\eqref{eq:secV-response}, giving
\begin{equation}
\begin{aligned}
\Delta_T\mathcal F_{\beta,c}(\Omega)
={}&\sum_{m,n}
\frac{J_{|m|}^2(q_{mn}\rho_d)}{\|\psi_{mn}\|^2}
\int_{-\infty}^{\infty}
\frac{dk\,n_\beta(\omega_{kmn})}{4\pi\omega_{kmn}}
\\
&\times\Big[
|\hat\chi(\Omega+\omega_{kmn})|^2
+|\hat\chi(\Omega-\omega_{kmn})|^2
\Big].
\end{aligned}
\label{eq:secV-thermal-response}
\end{equation}
For real $\chi$, this correction is nonnegative and even in $\Omega$.
Its dependence on conicity enters through both the radial spectrum
and the mode norms.

The plots below use $\rho_d=0$, $d=R_1$,
$R_2=5R_1$, and $c=1,2,3,4,5$. At the axis, only the $m=0$
sector contributes. The temperature scans use
$\Omega_0R_1=10$, while the gap scan is performed at $TR_1=1$.

\begin{figure}[t]
    \centering
    \includegraphics[width=\columnwidth]{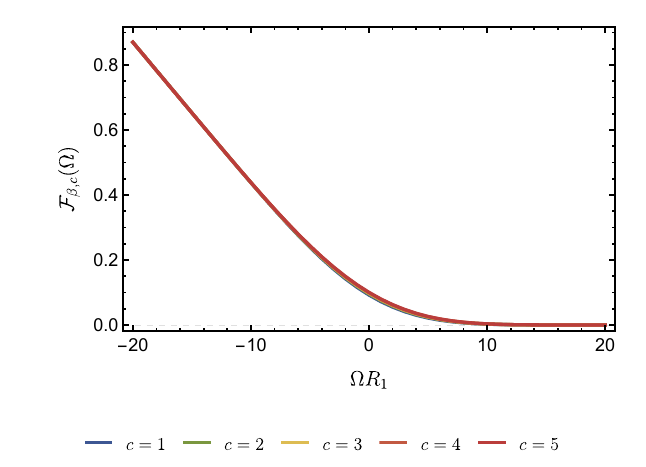}
    \caption{{Total detector response, $\mathcal F_{\beta,c}(\Omega)$, as a function of $\Omega R_1$ for $c=1,2,3,4,5$, with $TR_1=1$, $d/R_1=1$, $\rho_d=0$, and $R_2/R_1=5$. Negative gaps correspond to de-excitation of an initially excited detector.}}
    \label{fig:detector-total-response}
\end{figure}

{Figure~\ref{fig:detector-total-response} shows the total detector response as a function of the energy gap at fixed temperature. The response is dominated by de-excitation for negative gaps and is strongly suppressed for sufficiently large positive gaps. The small separation between the curves reflects the dependence of the radial spectrum and mode normalization on the exterior conicity.}

We compare each geometry with the $c=1$ reference at the same
$R_1$, $R_2$, temperature, and detector parameters. We distinguish
the total geometric contrast from its thermal contribution, with
$\beta=1/T$:
\begin{equation}
\begin{aligned}
\mathcal D_c(\Omega;T)
&=\mathcal F_{\beta,c}(\Omega)-\mathcal F_{\beta,1}(\Omega),
\\
\mathcal I_{\beta,c}(\Omega)
&=\Delta_T\mathcal F_{\beta,c}(\Omega)
-\Delta_T\mathcal F_{\beta,1}(\Omega).
\end{aligned}
\label{eq:secV-geometric-contrasts}
\end{equation}
Thus $\mathcal I_{\beta,c}(\Omega)
=\mathcal D_c(\Omega;T)-\mathcal D_c(\Omega;0)$; $\mathcal I_{\beta,c}$ excludes
the vacuum geometric contrast.

\begin{figure}[t]
    \centering
    \includegraphics[width=\columnwidth]
    {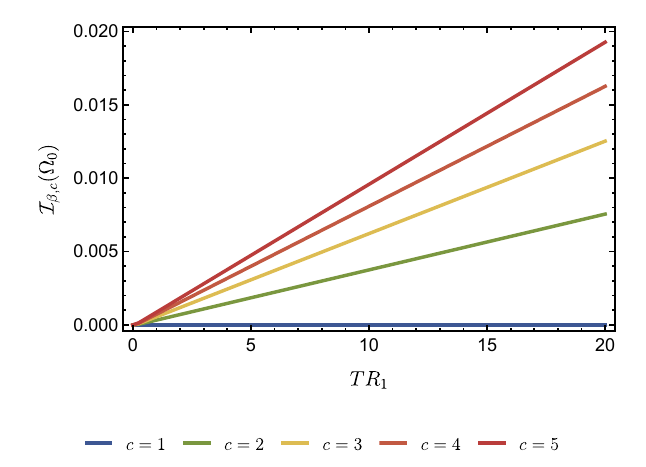}
    \caption{Thermal geometric contrast, $\mathcal I_{\beta,c}(\Omega_0)$, as a
 function of $TR_1$ for $c=1,2,3,4,5$, with $\Omega_0R_1=10$,
$d/R_1=1$, $\rho_d=0$, and $R_2/R_1=5$. The switching function is
 given by Eq.~\eqref{eq:secV-switching}; the $c=1$ contrast vanishes.}
    \label{fig:thermal_geometric_contrast}
\end{figure}

Figure~\ref{fig:thermal_geometric_contrast} shows $\mathcal I_{\beta,c}$ as a function of temperature.
For the parameters displayed, this contrast is positive for $c>1$,
increases with temperature, and is larger for larger conicity.
It vanishes at $T=0$ by construction and becomes approximately
linear in the upper part of the plotted temperature range.

To compare the total responses on a relative scale, we define
{
\begin{equation}
\mathcal C_c(T)
=\frac{\mathcal D_c(\Omega_0;T)}
{\mathcal F_{\beta,1}(\Omega_0)}.
\label{eq:secV-relative-contrast}
\end{equation}
This dimensionless contrast includes both vacuum and thermal contributions,
in contrast to $\mathcal I_{\beta,c}$, and vanishes identically
for $c=1$.
}

\begin{figure}[t]
    \centering
    \includegraphics[width=\columnwidth]
    {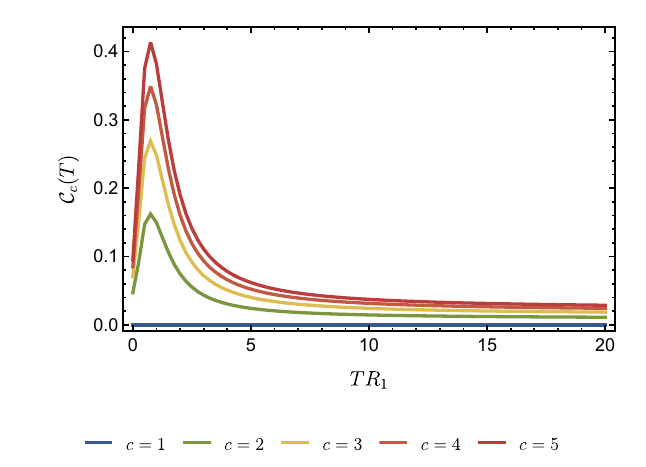}
    \caption{Relative geometric contrast in the total detector response,
 $\mathcal C_c(T)$, as a function of $TR_1$ for $c=1,2,3,4,5$.
 The parameters are $\Omega_0R_1=10$, $d/R_1=1$, $\rho_d=0$,
 and $R_2/R_1=5$.}
    \label{fig:relative_geometric_contrast}
\end{figure}

{For the chosen parameters, Fig.~\ref{fig:relative_geometric_contrast} shows a maximum at an
intermediate temperature followed by a decrease. For example,
at $c=5$ the maximum is approximately $\mathcal C_5\simeq0.41$ at
$TR_1\simeq0.7$.} 

{
At high temperature, with the gap, switching, and geometry held
fixed, the total response behaves as
\begin{equation}
\mathcal F_{\beta,c}(\Omega_0)
=A_c(\Omega_0)T+O(1),
\qquad T\to\infty,
\label{eq:secV-highT-response}
\end{equation}
where $A_c$ is obtained from Eq.~\eqref{eq:secV-thermal-response}
by replacing $n_\beta(\omega_{kmn})$ with $1/\omega_{kmn}$.
The uniform bound $0\leq T/\omega-n_\beta(\omega)\leq1/2$,
valid for all $\omega,T>0$, bounds the error in the thermal
contribution by one half of the sum of the vacuum responses at
gaps $\pm\Omega_0$, both finite for the switching in
Eq.~\eqref{eq:secV-switching}. Adding the temperature-independent
vacuum contribution therefore leaves a bounded remainder in
Eq.~\eqref{eq:secV-highT-response}. Since $A_1>0$,
}
{
\begin{equation}
\lim_{T\to\infty}\mathcal C_c(T)
=\frac{A_c(\Omega_0)}{A_1(\Omega_0)}-1.
\label{eq:secV-highT-contrast}
\end{equation}
}
For $c=2,3,4,5$ and the detector parameters used here, the plateau is nonzero and depends on the detector gap
and switching protocol as well as the geometry. This limit explains
the saturation at high temperature, while the intermediate-temperature
maximum is observed for the parameter choices shown and is not asserted as a general feature.

{
The high-temperature limit is taken at fixed gap, switching, and geometry. Its interpretation as a transition probability still requires $\lambda^2\mathcal F_{\beta,c}\ll1$.
}

\begin{figure}[t]
    \centering
    \includegraphics[width=\columnwidth]
    {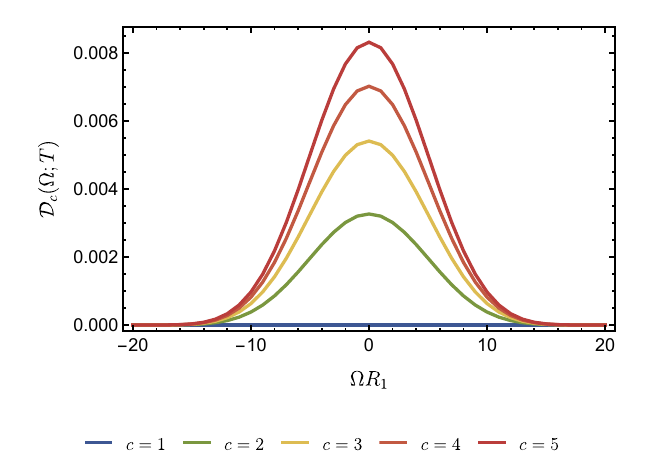}
    \caption{Total geometric contrast, $\mathcal D_c(\Omega;T)$, as a function
 of $\Omega R_1$ for $c=1,2,3,4,5$, with $TR_1=1$, $d/R_1=1$,
$\rho_d=0$, and $R_2/R_1=5$. Negative gaps represent
 de-excitation of an initially excited detector.}
    \label{fig:gap_geometric_contrast}
\end{figure}

Figure~\ref{fig:gap_geometric_contrast} shows the total geometric contrast \(\mathcal D_c(\Omega;T)\) as a function of the detector energy gap at fixed temperature. {For the parameters considered, the contrast is maximal at \(\Omega=0\) and decreases across the central lobe as \(|\Omega|\) increases.} This behavior reflects the frequency dependence of the switching function, which determines how different field modes contribute to the detector response. Since the interaction duration is finite, the detector probes a range of field frequencies rather than a single frequency.

The symmetry of the total geometric contrast under $\Omega\to-\Omega$ can be understood in terms of the field commutator. For a free scalar field, the antisymmetric part of the Wightman function is given by
\begin{equation}
\begin{aligned}
W_{\beta,c}(x,x')-W_{\beta,c}(x',x)
&=\langle[\hat\psi(x),\hat\psi(x')]\rangle_\beta\\
&=i\Delta_c(x,x'),
\end{aligned}
\end{equation}
where $\Delta_c(x,x')$ is the Pauli--Jordan function. This commutator is independent of the quantum state and is determined by the field equation and the geometry. For a static detector at radial position $\rho_d$, if the interaction duration satisfies $d<2(R_1-\rho_d)$, the causal diamonds connecting any two points of its trajectory within the switching interval lie entirely in the flat interior. Consequently, the commutator coincides with its Minkowski counterpart, independently of $c$. For a massless scalar field in four dimensions, along the detector trajectory we have

\begin{equation}
i\Delta_c(\tau,\tau')
=\frac{i}{2\pi}\delta'(\tau-\tau').
\end{equation}
Using the commutator in the response function gives
\begin{equation}
\mathcal F_{\beta,c}(-\Omega)-\mathcal F_{\beta,c}(\Omega)
=\frac{\Omega}{2\pi}
\int_{-\infty}^{\infty}d\tau\,\chi^2(\tau).
\label{eq:revised-gap-asymmetry}
\end{equation}
The boundary term vanishes because $\chi$ has compact support.
The right-hand side is independent of both temperature and conicity within the stated duration range, and therefore cancels when the responses for $c$ and $c=1$ are subtracted. Hence,
\begin{equation}
\mathcal D_c(-\Omega;T)=\mathcal D_c(\Omega;T).
\end{equation}
For our choice $\rho_d=0$ and $d=R_1$, the required condition is satisfied, and the geometric contrast is thus an even function of the detector energy gap at any temperature.

\section{Thermal contribution to vacuum polarization}\label{sec:polarization}

The thermal bath modifies the local fluctuations of the quantum field, an effect quantified by the vacuum polarization \(\langle \hat{\psi}^2(x) \rangle\). {Closely related vacuum-polarization observables in conical backgrounds, including the effects of cylindrical boundaries, have been studied in Refs.~\cite{Linet1987,FrolovSerebriany1987,BezerraMello2006}.} To isolate the finite-temperature contribution from the divergent zero-temperature fluctuations, we define the difference
\begin{equation}
    \Delta_T \langle \hat{\psi}^2(x) \rangle \equiv \lim_{x' \to x} \left[ W_\beta(x, x') - W_\infty(x, x') \right],
\end{equation}
where \(W_\infty\) is the vacuum Wightman function obtained by taking \(\beta \to \infty\). 

Using the mode expansion from Sec.~\ref{sec:wightman}, subtracting the vacuum part, and taking the coincidence limit \(x' \to x\) (which sets the spatial and temporal phases to unity), the thermal vacuum polarization reduces to
{
\begin{equation}
    \Delta_T \langle \hat{\psi}^2(\rho) \rangle = \sum_{m,n} \frac{|J_{|m|}(q_{mn}\rho)|^2}{\|\psi_{mn}\|^2} \int_{-\infty}^{+\infty} \frac{dk\,n_\beta(\omega_{kmn})}{4\pi^2 \omega_{kmn}}.
    \label{eq:Delta_polarization_k}
\end{equation}
}
To evaluate the integral over the longitudinal momentum \(k\), we expand the Bose-Einstein distribution as a geometric series, \(1/(e^{\beta\omega} - 1) = \sum_{j=1}^{\infty} e^{-j\beta\omega}\), and perform the substitution \(k = q\sinh(u)\). This yields
\begin{equation}
    \int_{-\infty}^{+\infty} \frac{dk}{\sqrt{k^2 + q^2}} e^{-j\beta\sqrt{k^2 + q^2}} = 2 K_0(j\beta q),
\end{equation}
where \(K_0\) is the modified Bessel function of the second kind. Substituting this back into Eq.~\eqref{eq:Delta_polarization_k}, we obtain the final expression
{
\begin{equation}
    \Delta_T \langle \hat{\psi}^2(\rho) \rangle = \frac{1}{2\pi^2} \sum_{m,n} \frac{|J_{|m|}(q_{mn}\rho)|^2}{\|\psi_{mn}\|^2} \sum_{j=1}^{+\infty} K_0(j\beta q_{mn}).
    \label{eq:vacuum_polarization_final}
\end{equation}
}
{This shows that the external conical deficit leaves an imprint on the local field fluctuations inside the flat region through the conicity dependence of $\|\psi_{mn}\|$ and $q_{mn}$.}

{
To compare the conical geometries with the $c=1$ reference, we define the thermal vacuum-polarization contrast at the symmetry axis by
\begin{equation}
\mathcal P_c(T)\equiv
\Delta_T\langle\hat\psi^2(0)\rangle_c-
\Delta_T\langle\hat\psi^2(0)\rangle_1.
\label{eq:polarization-contrast-def}
\end{equation}
}

\begin{figure}[t]
\centering
\includegraphics[width=\columnwidth]{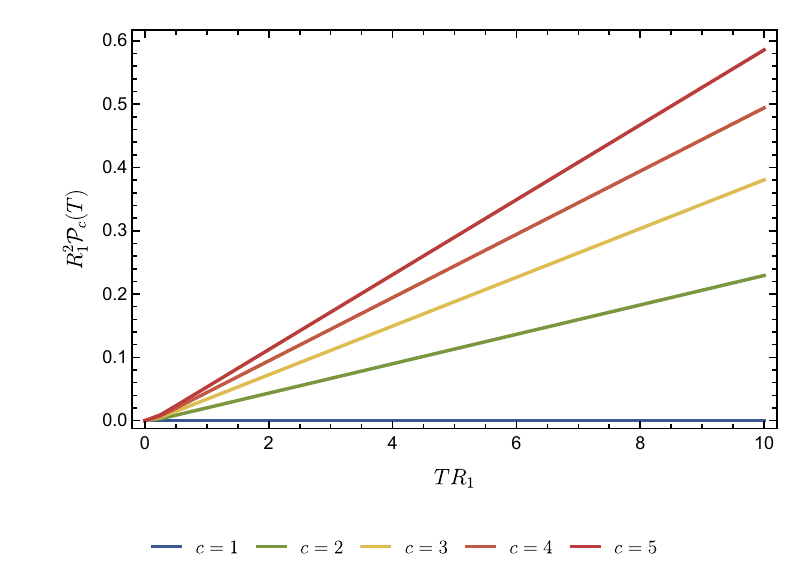}
\caption{Thermal vacuum-polarization difference at the symmetry
axis, $R_1^2\mathcal P_c(T)$, as a function of $TR_1$ for
$c=1,2,3,4,5$, with $R_2/R_1=5$. The $c=1$ curve vanishes
identically.}
\label{fig:thermal-polarization-contrast}
\end{figure}

{
The nearly straight curves in Fig.~\ref{fig:thermal-polarization-contrast}
arise from a cancellation of the leading local thermal contribution.
At a fixed point inside the shell, each cavity has the same
$T^2/12$ term as unbounded Minkowski space. This term cancels
in the difference between geometries, leaving at the axis
\begin{equation}
\mathcal P_c(T)=T\,\delta_c b(0)-v_c(0)
+O\!\left(T^3e^{-4\pi T R_1}\right),
\label{eq:polarization}
\end{equation}
as $T\to\infty$ at fixed geometry. Here $\delta_c b(0)$ is the
regular difference between the static Green functions of the two
cavities, defined in Eq.~\eqref{eq:regular}, and
$v_c(0)$ is their finite vacuum polarization contrast, obtained
by subtracting the vacuum two-point functions before taking
coincidence. Appendix~\ref{app:highT} derives this result
from a Matsubara representation: the zero-frequency term gives
the linear coefficient, while the nonzero frequencies give an
exponentially small remainder. Subtracting the vacuum produces
the intercept $-v_c(0)$, so the high-temperature asymptotes need
not pass through the origin even though $\mathcal P_c(0)=0$.

For $R_2/R_1=5$ and $c=2,3,4,5$, the static coefficients are
positive and increase with $c$. Appendix~\ref{app:green} gives
an integral representation for these coefficients.
}

The detector contrast introduced in Sec.~\ref{sec:detector} can now be compared with the polarization contrast. {For the axial detector, $\rho_d=0$,} and an interaction duration $d<2R_1$, Appendix~\ref{app:highT} gives
\begin{equation}
\lim_{T\to\infty}\frac{\mathcal I_{\beta,c}(\Omega)}{T}
=2\pi|\hat\chi(\Omega)|^2
\lim_{T\to\infty}\frac{\mathcal P_c(T)}{T}.
\label{eq:detector-polarization-slope}
\end{equation}
{
Before a light signal can return from the shell, the static term
in the relative two-point function is constant over the detector's
sampling interval. Integrating this term against the switching
function gives the factor $2\pi|\hat\chi(\Omega)|^2$. At fixed
gap and switching, the high-temperature slopes of the two
contrasts therefore probe the same geometric coefficient.
}

An exact relation between the detector response and the polarization follows from the zeroth spectral moment. We define
\begin{equation}
M_{n,c}=\int_{-\infty}^{\infty}\frac{d\Omega}{2\pi}\,\Omega^n\Delta_T\mathcal F_{\beta,c}(\Omega),
\qquad n=0,2,
\label{eq:detector-moments}
\end{equation}
and introduce the switching autocorrelation
\begin{equation}
C_\chi(s)=\int_{-\infty}^{\infty}du\,\chi(u+s/2)\chi(u-s/2).
\label{eq:switching-autocorrelation}
\end{equation}
Stationarity gives
\begin{equation}
\Delta_T\mathcal F_{\beta,c}(\Omega)
=\int_{-\infty}^{\infty}ds\,e^{-i\Omega s}C_\chi(s)\Delta_TW_{\beta,c}(s).
\label{eq:stationary-detector-response}
\end{equation}
{The local quantities below are evaluated at the detector position $\rho=\rho_d$.} Using the Fourier representation of the Dirac delta distribution, the zeroth moment becomes
\begin{equation}
M_{0,c}=A_\chi\,\Delta_T\langle\hat\psi^2\rangle_c,
\qquad A_\chi=C_\chi(0).
\label{eq:detector-polarization-moment}
\end{equation}
{Thus, the gap-integrated thermal detector response is proportional to the local thermal field fluctuation, with switching-dependent normalization $A_\chi$.}

\section{Thermal contribution to the energy-momentum tensor}\label{sec:stress}

{
The thermal contribution to the expectation value of the energy-momentum tensor is obtained by applying a point-splitting differential operator to the thermal Wightman function,
\begin{equation}
    \Delta_T \langle T_{\mu\nu}(x) \rangle = \lim_{x' \to x} D_{\mu\nu}(x, x') \Delta_T W(x, x'),
\end{equation}
where
\begin{equation}
{
\begin{aligned}
D_{\mu\nu}(x, x')
&= g_{\nu}{}^{\nu'}(x, x') \,\nabla_\mu \nabla_{\nu'} \\
&\quad - \frac{1}{2} g_{\mu\nu}(x) \, g^{\alpha\alpha'}(x, x') \,\nabla_\alpha \nabla_{\alpha'}.
\end{aligned}
}
\end{equation}
}

Since the interior region is flat, covariant derivatives
acting on the scalar two-point function reduce to partial
derivatives. We express the thermal energy-momentum tensor
in the locally orthonormal frame of static observers,
\begin{equation}
e_{\hat t}=\partial_t,\qquad
e_{\hat\rho}=\partial_\rho,\qquad
e_{\hat\phi}=\frac{1}{\rho}\partial_\phi,\qquad
e_{\hat z}=\partial_z.
\end{equation}
In this frame, the off-diagonal components vanish by
symmetry, and we write
\begin{equation}
\Delta_T\langle T_{\hat a\hat b}\rangle
=\operatorname{diag}(E,P_\rho,P_\phi,P_z),
\label{eq:thermal-stress-physical}
\end{equation}
where $E=\Delta_T\varepsilon$ is the thermal contribution
to the energy density and $P_i=\Delta_T p_i$
($i=\rho,\phi,z$) are the corresponding principal
pressures. The azimuthal pressure at the symmetry axis
is defined by its regular limit as $\rho\to0$.

Applying the point-splitting operator and taking the
coincidence limit, we obtain
{
\begin{align}
{E} &= {\sum_{m,n}\frac{1}{\|\psi_{mn}\|^2}
\int\frac{dk\,n_\beta(\omega_{kmn})}{8\pi^2\omega_{kmn}}}
\nonumber\\
&\quad{\times\Bigg[
q_{mn}^2[J'_{|m|}(q_{mn}\rho)]^2}
\nonumber\\[-0.2ex]
&\qquad{
+\left(2k^2+q_{mn}^2+\frac{m^2}{\rho^2}\right)
J_{|m|}^2(q_{mn}\rho)\Bigg]},
\label{eq:Ttt}\\[1ex]
P_\rho &= \sum_{m,n}\frac{1}{\|\psi_{mn}\|^2}
\int\frac{dk\,n_\beta(\omega_{kmn})}{8\pi^2\omega_{kmn}}
\nonumber\\
&\quad\times\Big[
q_{mn}^2[J'_{|m|}(q_{mn}\rho)]^2
+\left(q_{mn}^2-\frac{m^2}{\rho^2}\right)
J_{|m|}^2(q_{mn}\rho)\Big],
\label{eq:Trho}\\[1ex]
P_\phi &= \sum_{m,n}\frac{1}{\|\psi_{mn}\|^2}
\int\frac{dk\,n_\beta(\omega_{kmn})}{8\pi^2\omega_{kmn}}
\nonumber\\
&\quad\times\Big[
-q_{mn}^2[J'_{|m|}(q_{mn}\rho)]^2
+\left(q_{mn}^2+\frac{m^2}{\rho^2}\right)
J_{|m|}^2(q_{mn}\rho)\Big],
\label{eq:Tphi}\\[1ex]
{P_z} &= {\sum_{m,n}\frac{1}{\|\psi_{mn}\|^2}
\int\frac{dk\,n_\beta(\omega_{kmn})}{8\pi^2\omega_{kmn}}}
\nonumber\\
&\quad{\times\Bigg[
-q_{mn}^2[J'_{|m|}(q_{mn}\rho)]^2}
\nonumber\\[-0.2ex]
&\qquad{
+\left(2k^2+q_{mn}^2-\frac{m^2}{\rho^2}\right)
J_{|m|}^2(q_{mn}\rho)\Bigg].}
\label{eq:Tzz}
\end{align}
}

\begin{figure}[t]
    \centering
    \includegraphics[width=\columnwidth]{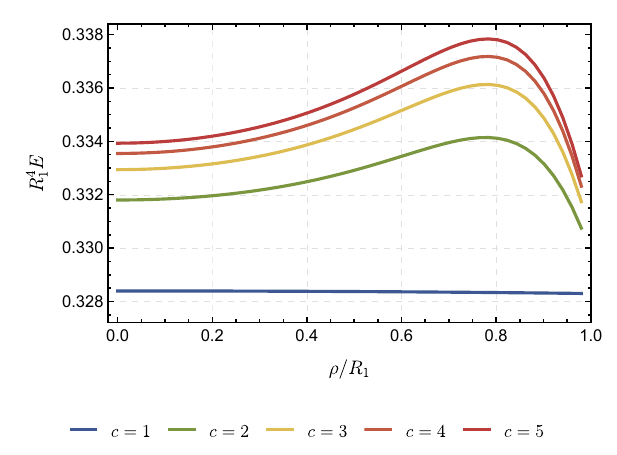}
    \caption{{Radial dependence of the thermal energy density, $R_1^4E$, inside the cylindrical shell for $c=1,2,3,4,5$. The parameters are $R_2/R_1=5$ and $TR_1=1$.}}
    \label{fig:thermal-energy-density}
\end{figure}

\begin{figure}[t]
    \centering
    \includegraphics[width=\columnwidth]{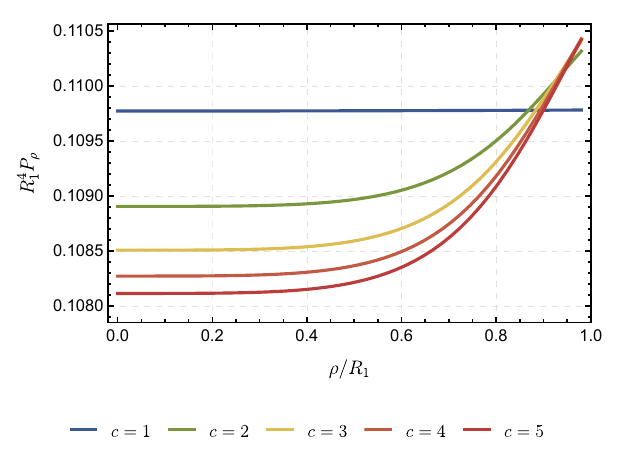}
    \caption{{Radial dependence of the thermal radial pressure, $R_1^4P_\rho$, inside the cylindrical shell for $c=1,2,3,4,5$. The parameters are $R_2/R_1=5$ and $TR_1=1$.}}
    \label{fig:thermal-pressure-rho}
\end{figure}

\begin{figure}[t]
    \centering
    \includegraphics[width=\columnwidth]{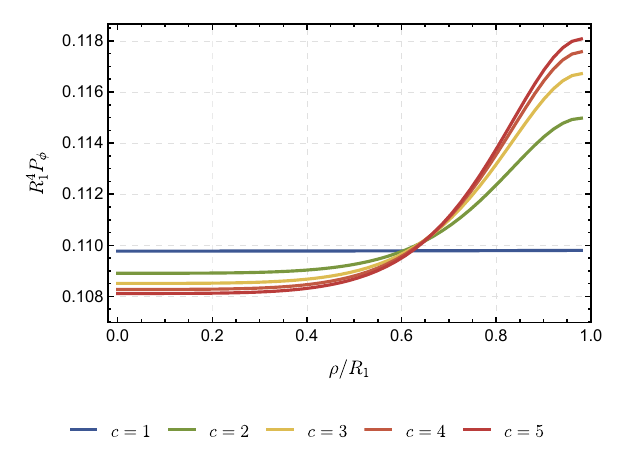}
    \caption{{Radial dependence of the thermal azimuthal pressure, $R_1^4P_\phi$, inside the cylindrical shell for $c=1,2,3,4,5$. The parameters are $R_2/R_1=5$ and $TR_1=1$.}}
    \label{fig:thermal-pressure-phi}
\end{figure}

\begin{figure}[t]
    \centering
    \includegraphics[width=\columnwidth]{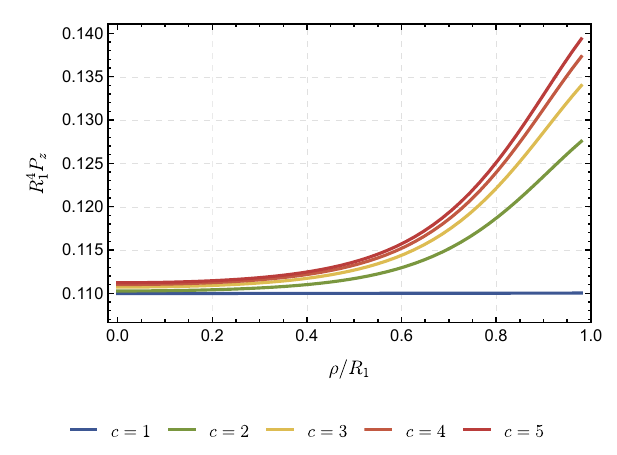}
    \caption{{Radial dependence of the thermal longitudinal pressure, $R_1^4P_z$, inside the cylindrical shell for $c=1,2,3,4,5$. The parameters are $R_2/R_1=5$ and $TR_1=1$.}}
    \label{fig:thermal-pressure-z}
\end{figure}

{In these expressions, \(J_{|m|}(q_{mn}\rho)\) and \(J'_{|m|}(q_{mn}\rho)\) denote the Bessel function and its derivative with respect to its argument, respectively.}  {Figures~\ref{fig:thermal-energy-density}--\ref{fig:thermal-pressure-z} display the resulting radial profiles separately. For the parameters shown, the energy density and longitudinal pressure are enhanced relative to the $c=1$ reference, whereas the transverse pressures lie below their reference values near the axis and cross them farther out. The comparison therefore reveals anisotropic changes rather than a uniform enhancement of all components.}

The energy density and pressures satisfy the local
conservation equation
\begin{equation}
\frac{dP_\rho}{d\rho}
+\frac{P_\rho-P_\phi}{\rho}=0.
\label{eq:thermal-conservation}
\end{equation}
Furthermore, the thermal contribution to the trace
of the energy-momentum tensor is
\begin{equation}
\tau_T=-E+P_\rho+P_\phi+P_z.
\label{eq:thermal-trace}
\end{equation}

{
The second spectral moment defined in Sec.~\ref{sec:polarization} also determines the thermal fluctuation of the time derivative of the field. Using Eq.~\eqref{eq:stationary-detector-response} and the Fourier representation of $\delta''(s)$ gives
\begin{equation}
M_{2,c}=B_\chi\,\Delta_T\langle\hat\psi^2\rangle_c
+A_\chi\,\Delta_T\langle(\partial_t\hat\psi)^2\rangle_c,
\qquad B_\chi=-C_\chi''(0).
\label{eq:detector-second-moment}
\end{equation}
Together with Eq.~\eqref{eq:detector-polarization-moment}, this yields
\begin{equation}
\Delta_T\langle(\partial_t\hat\psi)^2\rangle_c
=\frac{1}{A_\chi}
\left(M_{2,c}-\frac{B_\chi}{A_\chi}M_{0,c}\right).
\label{eq:temporal-fluctuation-moments}
\end{equation}
For a massless, minimally coupled scalar field in the flat interior region,\footnote{{Here $\boldsymbol{\nabla}$ denotes the spatial gradient in the flat interior, so $(\boldsymbol{\nabla}\hat\psi)^2=(\partial_\rho\hat\psi)^2+\rho^{-2}(\partial_\phi\hat\psi)^2+(\partial_z\hat\psi)^2$.}}
\begin{align}
E&=\frac12\Delta_T\left\langle
(\partial_t\hat\psi)^2+(\boldsymbol{\nabla}\hat\psi)^2
\right\rangle,\nonumber\\
\tau_T&=\Delta_T\left\langle
(\partial_t\hat\psi)^2-(\boldsymbol{\nabla}\hat\psi)^2
\right\rangle.
\end{align}
Consequently,
\begin{equation}
E+\frac{\tau_T}{2}
=\Delta_T\langle(\partial_t\hat\psi)^2\rangle.
\label{eq:energy-trace-relation}
\end{equation}
Using Eq.~\eqref{eq:temporal-fluctuation-moments} in the two geometries and subtracting the $c=1$ reference gives, at the symmetry axis,
\begin{equation}
\begin{aligned}
&\left.\left[
\left(E+\frac{\tau_T}{2}\right)_c-
\left(E+\frac{\tau_T}{2}\right)_1
\right]\right|_{\rho=0}
\\
&\qquad=\frac{1}{\pi A_\chi}
\int_0^\infty d\Omega\,
\left(\Omega^2-\frac{B_\chi}{A_\chi}\right)
\mathcal I_{\beta,c}(\Omega).
\end{aligned}
\label{eq:detector-stress-sum-rule}
\end{equation} For the switching function in Eq.~\eqref{eq:secV-switching},
\begin{equation}
A_\chi=\frac{35d}{128},\qquad
\frac{B_\chi}{A_\chi}=\frac{16\pi^2}{7d^2}.
\end{equation}
Equation~\eqref{eq:detector-stress-sum-rule} shows that the gap-integrated detector response determines the local combination $E+\tau_T/2$, rather than the energy density alone. It does not imply proportionality between the local energy density and the detector response at a fixed gap.
}

Additionally, in the flat interior,
$0<\rho<R_1$, the radial component of
$\nabla_\mu\Delta_T\langle T^\mu{}_\nu\rangle=0$ gives
\begin{equation}
  \frac{d}{d\rho}(\rho P_\rho)=P_\phi,
  \qquad
  P_\rho(\rho)=\frac{1}{\rho}\int_0^\rho P_\phi(s)\,ds .
  \label{eq:thermal-stress-balance}
\end{equation}
Regularity at the axis fixes the integration constant and implies
$P_\rho(0)=P_\phi(0)$. The same integral relation holds for the
difference between any two conicities. This accounts for the ordering
of the crossings in Figs.~\ref{fig:thermal-pressure-rho} and~\ref{fig:thermal-pressure-phi}. For
$c=2,3,4,5$, the azimuthal pressure rises above its $c=1$ reference
at $\rho/R_1\simeq 0.60$--$0.62$. The radial pressure crosses its
reference farther out, at $\rho/R_1\simeq 0.87$--$0.90$, where
the accumulated azimuthal excess offsets the deficit near the axis.

\section{Conclusions}\label{Conclusions}

We have investigated the thermal response of a massless,
minimally coupled scalar field in a cylindrical-shell spacetime
with a flat interior and a conical exterior. The comparison
keeps the circumferential radii $R_1$ and $R_2$ fixed and uses
the same matching conditions, outer Dirichlet boundary condition,
and detector protocol in all geometries. Although the interior
metric is independent of $c$, the radial eigenvalues and mode
norms retain information about the exterior geometry.

For the parameters studied, the thermal contribution to the
detector contrast grows with temperature, while the relative
contrast of the total responses first increases and then
approaches a finite plateau. The controlled high-temperature asymptotics derived in Appendix~\ref{app:highT} explain this limiting behaviour; the intermediate-temperature
maximum depends on the chosen gap and switching protocol and
does not by itself establish optimal statistical distinguishability.

{
At the symmetry axis, the common $T^2/12$ contribution to the
thermal polarization cancels between the two cavities. The remaining
high-temperature contrast is linear, with a coefficient given by
the regular relative static Green function. For the axial detector,
$\rho_d=0$, and a switching function of duration $d<2R_1$, the
Matsubara representation together with finite propagation speed gives
}
\begin{equation}
\lim_{T\to\infty}\frac{\mathcal I_{\beta,c}(\Omega)}{T}
=2\pi|\hat\chi(\Omega)|^2
\lim_{T\to\infty}\frac{\mathcal P_c(T)}{T}.
\label{eq:conclusion-slope-relation}
\end{equation}
Thus the two slopes contain the same static geometric
coefficient, while the detector introduces a temporal weighting.
This relation concerns fixed gap and duration and does not
assert proportionality at arbitrary temperature.

The thermal energy density and principal pressures provide
complementary information about the radial dependence of the
field fluctuations. Local conservation explains the ordering
of the pressure crossings, while gap-integrated response moments
determine the polarization and the combination $E+\tau_T/2$,
rather than the energy density alone. Together, these results
relate local thermal observables to the global field dynamics
for the specified family of finite cavities. Other matching
conditions or longer interaction durations provide natural
tests of the scope of these relations.

\begin{acknowledgments}
L.G.B. would like to thank the Coordenação de Aperfeiçoamento de Pessoal de Nível Superior -- Brasil (CAPES) -- Finance Code 001 for financial support. L.G.B. also wishes to express gratitude to CENTRA for its hospitality. V.H.M.R. acknowledges the financial support from Funda\c{c}\~ao de Amparo \`a Pesquisa do Estado de S\~ao Paulo (FAPESP) under Grant No.~2026/19411-0. J.P.M.P. acknowledges partial support from Conselho Nacional de Desenvolvimento
Cient\'ifico e Tecnol\'ogico (CNPq, Brazil) under Grant No.~305194/2025-9 and by
Funda\c{c}\~ao de Amparo \`a Pesquisa do Estado de S\~ao Paulo (FAPESP) under
Grant No.~2024/00923-6.
R.A.M. acknowledges partial support from the Conselho Nacional de
Desenvolvimento Cient\'ifico e Tecnol\'ogico (CNPq, Brazil) under
Grant No.~316780/2023-5 and from the Funda\c{c}\~ao de Amparo \`a
Pesquisa do Estado de S\~ao Paulo (FAPESP) under Grant No.~2024/00923-6.
\end{acknowledgments}

{
\section*{AI Use Disclosure}
The authors used OpenAI ChatGPT and OpenAI Codex tools as interactive
aids for exploratory scientific discussion, derivation checks, editing, LaTeX preparation,
and auxiliary code/plot checks. The authors directed the use of these tools, reviewed and
independently verified the resulting suggestions, and remain fully responsible for this work.
}

\appendix
\section{Controlled high-temperature asymptotics}
\label{app:highT}

{
The linear high-temperature terms in
Secs.~\ref{sec:detector} and~\ref{sec:polarization} are determined
by a static Green function. We derive this coefficient from the
thermal mode sum and control the remaining terms over time
intervals shorter than the first return from the shell.
Throughout this appendix, $\delta_cX=X_c-X_1$ compares cavities
at the same $R_1$, $R_2$, and temperature, while $\Delta_T$
subtracts the vacuum contribution within each cavity.

\subsection{Relative Green functions and the return time}

{Let $L_c$ be the nonnegative self-adjoint realization
of the spatial Laplacian $-\Delta_{h_c}$ on $L^2(\Sigma_c,d\mu_c)$,
where $\Sigma_c$ is a constant-time hypersurface and $d\mu_c$ its
induced volume measure. Self-adjointness follows from the
representation theorem for closed quadratic forms applied to
the Dirichlet energy form on
$H_0^1(\Sigma_c)$~\cite[Theorem~2.13]{Teschl}.
The corresponding operator incorporates the matching conditions
at the shell and the Dirichlet condition at the outer wall
described in Secs.~\ref{sec:spacetime} and~\ref{sec:field}.}

The spatial Green function of $L_c+\kappa^2$
is the kernel of its inverse, or resolvent:
\[
 G_{\kappa,c}(\mathbf x,\mathbf x')
 =\sum_\alpha
 \frac{u_{\alpha,c}(\mathbf x)u_{\alpha,c}^*(\mathbf x')}
      {\lambda_{\alpha,c}+\kappa^2}.
\]
Here $u_{\alpha,c}$ are modes normalized with the spatial volume
measure, $\alpha=(k,m,n)$,
$\lambda_{\alpha,c}=k^2+q_{mn}(c)^2$, and $\sum_\alpha$ includes
the integral over $k$.

{The transverse spectrum consists of the eigenvalues
$q_{mn}(c)^2$ of the negative Laplacian on a cross section of
the cavity at fixed $z$. The indices $m$ and $n$ label the
angular and radial modes, respectively. Since this cross section
is bounded and the field vanishes at the outer wall, the
Poincar\'e inequality gives a strictly positive lower bound
on the transverse spectrum~\cite[Theorem~4.9]{Hunter},
\[
 q_{\min}^2(c)\equiv\inf_{m,n}q_{mn}(c)^2>0.
\]
Although the longitudinal momentum $k$ is continuous, its
contribution $k^2$ is nonnegative. Hence
$\lambda_{\alpha,c}\geq q_{\min}^2(c)$, and the spectral
theorem~\cite[Chap.~VIII]{ReedSimonI} gives
\[
 \|(L_c+\kappa^2)^{-1}\|
 \leq\frac{1}{q_{\min}^2(c)+\kappa^2},
 \qquad \kappa\geq0.
\]
In particular, $L_c^{-1}$ is bounded.}

All kernel differences below have both spatial arguments in the
common flat interior. There the operators and their point sources
agree, so
$g_\kappa=G_{\kappa,c}-G_{\kappa,1}$ satisfies the homogeneous
equation in each argument. The common short-distance singularity
cancels, and $g_\kappa$ is smooth at coincidence. In particular,
with $G_{0,\mathrm M}(\mathbf x,\mathbf x')
=1/(4\pi|\mathbf x-\mathbf x'|)$, define
\begin{align}
 b_c(\rho)&=\lim_{\mathbf x'\to\mathbf x}
   (G_{0,c}-G_{0,\mathrm M})(\mathbf x,\mathbf x'),\nonumber\\
 \delta_cb(\rho)&=g_0(\mathbf x,\mathbf x)=b_c(\rho)-b_1(\rho).
 \label{eq:regular}
\end{align}
Appendix~\ref{app:green} gives an explicit radial construction
of this static coefficient.

The relevant time scale follows from wave propagation. Write
$s=t-t'$ and introduce
$C_c(s)=\cos(s\sqrt{L_c})$ and
$S_c(s)=\sin(s\sqrt{L_c})/\sqrt{L_c}$, which propagate initial
displacement and initial velocity, respectively.
A wave initially supported in a small neighborhood $U$ of the
observer must reach the shell and return before the exterior
geometry can affect its value in $U$. If $a_U$ is the distance
from $U$ to the shell, the restricted cosine kernels therefore
agree for $|s|<2a_U$. The same holds for the sine kernels since
$S_c(s)=\int_0^s C_c(u)\,du$. Shrinking $U$ to a point at radius
$\rho$ gives
\[
 \delta_cC(s)=\delta_cS(s)=0,
 \qquad |s|<\Trt=2(R_1-\rho).
\]
Related localization estimates based on finite propagation
speed are discussed in Ref.~\cite{LiStrohmaier2016}.

\subsection{Matsubara representation in real time}

In terms of the spatial modes, the Klein--Gordon modes are
$\Psi_{\alpha,c}(t,\mathbf x)
=e^{-i\omega_{\alpha,c}t}u_{\alpha,c}(\mathbf x)/
\sqrt{2\omega_{\alpha,c}}$, with
$\omega_{\alpha,c}=\sqrt{\lambda_{\alpha,c}}$.
Combining their positive- and negative-frequency thermal
weights gives $1+2n_\beta(\omega)=\coth(\beta\omega/2)$ in the
cosine part and a temperature-independent sine part. Thus
$W_{\beta,c}$ is the spatial kernel of
\begin{equation}
\frac{\coth(\beta\sqrt{L_c}/2)}{2\sqrt{L_c}}C_c(s)
-\frac{i}{2}S_c(s).
\label{eq:kms-wave-kernel}
\end{equation}
The sine term cancels between the cavities before return.
The equilibrium covariance retains the global geometry through
the function of $L_c$ multiplying the cosine kernel.

The partial-fraction identity
$\coth u=u^{-1}+2u\sum_{j\geq1}(u^2+\pi^2j^2)^{-1}$
separates this thermal factor into
\begin{equation}
\begin{aligned}
\frac{\coth(\beta\sqrt{\lambda}/2)}{2\sqrt{\lambda}}
&=\frac{T}{\lambda}
 +2T\sum_{j=1}^{\infty}\frac{1}{\lambda+\kappa_j^2},\\
\kappa_j&=2\pi jT,\qquad \lambda>0.
\end{aligned}
\label{eq:kms-partial-fractions}
\end{equation}
This identity holds at every $T>0$. The zero-frequency
Matsubara term is $TL_c^{-1}$, and each pair of nonzero
frequencies $\pm\kappa_j$ contributes
$2T(L_c+\kappa_j^2)^{-1}$. The bound
$\|(L_c+\kappa_j^2)^{-1}\|\leq\kappa_j^{-2}$ gives convergence
in operator norm. We first apply these identities to spatially
smeared kernels in the interior; the estimates below justify
their pointwise coincidence limits. For any fixed $d<\Trt$,
the smearing supports can be chosen in a neighborhood $U$
with $2a_U>d$.

To recover the real-time dependence of each term, define the
relative restricted kernel
$Q_\kappa(s)=\delta_c[(L+\kappa^2)^{-1}C(s)]$.
The identities $\partial_s^2C_c=-L_cC_c$ and
$(L_c+\kappa^2)^{-1}L_c=1-\kappa^2(L_c+\kappa^2)^{-1}$ give
\[
 (\partial_s^2-\kappa^2)(L_c+\kappa^2)^{-1}C_c(s)=-C_c(s).
\]
Taking the difference eliminates the right-hand side before
return. Since $C_c(0)=1$ and $C_c'(0)=0$, we obtain
\begin{equation}
\begin{aligned}
(\partial_s^2-\kappa^2)Q_\kappa(s)&=0,\\
Q_\kappa(0)&=g_\kappa,\qquad Q_\kappa'(0)=0,
\end{aligned}
\label{eq:relative-resolvent-ode}
\end{equation}
for $|s|<\Trt$. Its solution is
$Q_\kappa(s)=g_\kappa\cosh(\kappa s)$, including
$Q_0(s)=g_0$. The cavity dependence is contained in the initial
value $g_\kappa$, while finite propagation fixes this time
dependence over the interval.

Substitution in Eq.~\eqref{eq:kms-partial-fractions} gives the
following representation along the static worldline:
\begin{equation}
\begin{aligned}
\delta_cW_\beta(s)
&=T\,\delta_cb(\rho)\\
&\quad+2T\sum_{j=1}^{\infty}
 g_{\kappa_j}(\mathbf x,\mathbf x)\cosh(\kappa_js),
\end{aligned}
\label{eq:local-matsubara}
\end{equation}
for $|s|<\Trt$. The static contribution is constant in $s$.
We next control the series, including the coincidence limit
used in this expression.

\subsection{Exponential estimate and coincidence}

We now show that the nonzero-frequency sum in
Eq.~\eqref{eq:local-matsubara} becomes exponentially small at
high temperature. Since $\kappa_j=2\pi jT$, this requires a
large-$\kappa$ estimate for their spatial coefficient
$g_\kappa=G_{\kappa,c}-G_{\kappa,1}$. Moreover, on a fixed
interval $|s|\leq d<\Trt$, the factor $\cosh(\kappa s)$ can
grow as $e^{\kappa d}$. The decay of $g_\kappa$ must compensate
for this growth. We obtain the needed estimate by expressing
its value at the observer in terms of a bounded spatial average.

Set $a=R_1-\rho=\Trt/2$. The cancellation of the point sources
in the two Green functions is essential here: their smooth
difference satisfies $\nabla^2g_\kappa=\kappa^2g_\kappa$ in
each argument throughout the ball of radius $a$ centered at
$\mathbf x$. For any regular solution $f$ of this homogeneous
equation, let $\bar f(r)$ denote its normalized average over
the sphere of radius $r<a$ centered at $\mathbf x$. Angular
averaging of the equation gives
\[
 (r^2\bar f')'=\kappa^2r^2\bar f.
\]
The solution regular at the center, with
$\bar f(0)=f(\mathbf x)$, is
$\bar f(r)=f(\mathbf x)\sinh(\kappa r)/(\kappa r)$.
Thus the value at the center is the spherical average
multiplied by $\kappa r/\sinh(\kappa r)$. Applying this
identity first in one argument of $g_\kappa$ and then in the
other, and taking the limit $r\uparrow a$ from inside, gives
\[
 g_\kappa(\mathbf x,\mathbf x)
 =\left[\frac{\kappa a}{\sinh(\kappa a)}\right]^2
   \overline{g_\kappa},
\]
where the bar denotes the double normalized surface average
over the limiting sphere. The square arises because both
arguments have been averaged.

It remains to bound this average independently of $\kappa$.
For this step we use the positive resolvents of the two
cavities separately. In either cavity, their spectral
representation gives
\[
 0\leq\overline{G_{\kappa,c}}
 =\sum_\alpha
   \frac{|\bar u_{\alpha,c}|^2}{\lambda_{\alpha,c}+\kappa^2}
 \leq\overline{G_{0,c}}<\infty,
\]
with $\bar u_{\alpha,c}$ the surface average of a mode.
The static average is finite because the local
$1/(4\pi|\mathbf y-\mathbf y'|)$ singularity is integrable
on a two-dimensional surface. Consequently,
$|\overline{g_\kappa}|
\leq\overline{G_{0,c}}+\overline{G_{0,1}}$
has a $\kappa$-independent bound. Since
$\sinh(\kappa a)\sim e^{\kappa a}/2$ at large $\kappa$,
each factor $\kappa a/\sinh(\kappa a)$ supplies the decay
$\kappa e^{-\kappa a}$. Their product gives
$\kappa^2e^{-2\kappa a}$, and $2a=\Trt$ yields
\begin{equation}
 |g_\kappa(\mathbf x,\mathbf x)|
 \leq C\kappa^2e^{-\kappa\Trt}
 \label{eq:local-resolvent-bound}
\end{equation}
for sufficiently large $\kappa$, with $C$ depending only on
the geometry and observation point.

To justify the coincidence limit in Eq.~\eqref{eq:local-matsubara},
fix $d/2<r<a$ and center spheres of radius $r$ at nearby points
$\mathbf y,\mathbf y'$. For each resolvent, Cauchy--Schwarz in
the mode sum bounds the absolute value of the mixed average
by the geometric mean of the two static averages with both
arguments on the same sphere. These remain bounded as the
centers vary near $\mathbf x$. Thus, for large $\kappa$,
$|g_\kappa(\mathbf y,\mathbf y')|\leq C_r\kappa^2e^{-2\kappa r}$.
Since $2r>d$, the series converges uniformly near coincidence
for $|s|\leq d$.

We can now return to the high-temperature limit at the
observation point, using the sharper estimate
\eqref{eq:local-resolvent-bound} with the full return time.
For sufficiently large $T$, every $\kappa_j=2\pi jT$,
$j\geq1$, lies in the range of that estimate. Combining it
with $\cosh(\kappa_js)\leq e^{\kappa_jd}$ gives
\[
 \sup_{|s|\leq d}
 |\delta_cW_\beta(s)-T\,\delta_cb(\rho)|
 \leq C' T^3\sum_{j=1}^\infty
 j^2e^{-2\pi jT(\Trt-d)}.
\]
The prefactor $T^3$ comes from $2T\kappa_j^2$ in the
Matsubara sum. Since $\Trt-d>0$, the sum is bounded by a
constant times $e^{-2\pi T(\Trt-d)}$ as $T\to\infty$.
It follows that
\begin{equation}
\begin{aligned}
\delta_cW_\beta(s)&=T\,\delta_cb(\rho)\\
&\quad+O\!\left(T^3e^{-2\pi T(\Trt-d)}\right),
\end{aligned}
\label{eq:local-highT}
\end{equation}
as $T\to\infty$ at fixed geometry, position, and $d<\Trt$,
uniformly for $|s|\leq d$. At equal times we may take $d=0$.
Thus the static Green function determines the linear term
throughout the interval, with an exponentially small error
that can also be integrated against the detector switching.

\subsection{Vacuum subtraction and the two observables}

Equation~\eqref{eq:local-highT} concerns the difference between
the full thermal two-point functions. To isolate the thermal
contributions to the observables in the main text, we use the
vacuum-subtracted contrast
$\delta_c\Delta_TW_\beta
=\delta_cW_\beta-\delta_cW_\infty$. Their constant terms at
high temperature therefore come from this temperature-independent
vacuum contribution. The polarization uses the equal-time
value of this contrast, while the detector response integrates
it over the sampling interval.

The vacuum contribution can be written using the same
relative resolvent. The spectral identity
\begin{equation}
\frac{1}{2\sqrt{\lambda}}
=\frac{1}{\pi}\int_0^\infty
\frac{d\kappa}{\lambda+\kappa^2}
\label{eq:vacuum-resolvent}
\end{equation}
replaces the thermal partial fractions in
Eq.~\eqref{eq:kms-partial-fractions}. Before return, the sine
term again cancels between the cavities. Applying
Eq.~\eqref{eq:vacuum-resolvent} to the cosine part of the
vacuum covariance and using
$Q_\kappa(s)=g_\kappa\cosh(\kappa s)$ from
Eq.~\eqref{eq:relative-resolvent-ode} gives
\[
 \delta_cW_\infty(s)=\frac{1}{\pi}\int_0^\infty
 g_\kappa(\mathbf x,\mathbf x)\cosh(\kappa s)\,d\kappa,
\]
for $|s|<\Trt$. The transverse gap controls the lower endpoint.
At large $\kappa$, Eq.~\eqref{eq:local-resolvent-bound} bounds
the integrand by a constant times
$\kappa^2e^{-\kappa(\Trt-|s|)}$, which is integrable in
$\kappa$ for every $|s|<\Trt$. At $s=0$, the integral is the
vacuum polarization contrast $v_c(\rho)$. On the axis,
$\Trt=2R_1$; taking $d=0$
in Eq.~\eqref{eq:local-highT} and subtracting $v_c(0)$ gives
Eq.~\eqref{eq:polarization}, with slope $\delta_cb(0)$ and
constant term $-v_c(0)$.

For the detector, take a sufficiently regular, real, compactly
supported switching $\chi$. Let $d$ be the diameter of its
entire support and assume $d<\Trt$ at $\rho=\rho_d$.
Using the autocorrelation $C_\chi$ defined in
Eq.~\eqref{eq:switching-autocorrelation}, stationarity gives
the total response contrast as
\[
 \mathcal D_c(\Omega;T)
 =\int ds\,e^{-i\Omega s}C_\chi(s)\delta_cW_\beta(s),
\]
with the two-point functions evaluated at the detector position.
Since $C_\chi(s)=0$ for $|s|>d$, all time differences sampled
by this integral lie in the interval where
Eq.~\eqref{eq:local-highT} is uniform. Its static term
$T\,\delta_cb$ is independent of $s$ and can be taken outside
the integral. The remaining switching factor is fixed by the
Fourier convention in Eq.~\eqref{eq:secV-Fourier}:
\[
 \int ds\,e^{-i\Omega s}C_\chi(s)
 =2\pi|\hat\chi(\Omega)|^2.
\]
This gives the total contrast. Subtracting its vacuum value
then gives the thermal contrast
$\mathcal I_{\beta,c}=\mathcal D_c(\Omega;T)
-\mathcal D_c(\Omega;0)$, so that
\begin{align}
 \mathcal D_c(\Omega;T)
 &=2\pi T\,\delta_cb\,|\hat\chi(\Omega)|^2+\mathcal R_c,
 \nonumber\\
 \mathcal I_{\beta,c}(\Omega)
 &=2\pi T\,\delta_cb\,|\hat\chi(\Omega)|^2
   -\mathcal D_c(\Omega;0)+\mathcal R_c.
 \label{eq:factorization}
\end{align}
Here $\delta_cb$ is evaluated at the detector position, and
$\mathcal R_c$ is the response integral of the remainder in
Eq.~\eqref{eq:local-highT}. Since $C_\chi$ is integrable, the
same bound gives $\mathcal R_c=O(T^3e^{-2\pi T(\Trt-d)})$
uniformly in $\Omega$. At the axis, dividing
Eq.~\eqref{eq:factorization} by $T$ and using
Eq.~\eqref{eq:polarization} gives Eq.~\eqref{eq:detector-polarization-slope}
as $T\to\infty$.

\section{Interior Green function}
\label{app:green}

We now construct the Green function used in Appendix~\ref{app:highT}
and obtain an integral for its static coefficient $\delta_cb$.
Both arguments lie in the flat interior. Write $\rho=\rho_-$
and $r=\rho_+$ for the radial coordinates on the two sides of the
shell, and abbreviate $R=R_1$, $B=R_2$.
The shell is at $\rho=R$ and $r=cR$, and the outer wall is at
$r=cB$.

\subsection{Radial construction and matching}

The angular and longitudinal Fourier expansion is
\[
 G_{\kappa,c}
 =\sum_{m\in\mathbb Z}\int_{\mathbb R}\frac{dk}{(2\pi)^2}\,
 e^{ik\Delta z+im\Delta\phi}H_{l,c}(\rho,\rho';p),
\]
where $l=|m|$ and $p=\sqrt{k^2+\kappa^2}$.
With the interior radial measure $\rho\,d\rho$, the radial
kernel obeys
\[
 \left[-\frac1\rho\partial_\rho(\rho\,\partial_\rho)
       +\frac{l^2}{\rho^2}+p^2\right]H_{l,c}
 =\frac{\delta(\rho-\rho')}{\rho}.
\]
For $p>0$, the homogeneous solutions are $I_l(p\rho)$ and
$K_l(p\rho)$. Regularity at the axis and the unit source
normalization give the form
\[
 \begin{aligned}
 H_{l,c}&=I_l(p\rho_<)K_l(p\rho_>)\\
 &\quad+\alpha_{l,c}(p)I_l(p\rho)I_l(p\rho'),
 \end{aligned}
\]
where $\rho_<$ and $\rho_>$ are the smaller and larger of
$\rho,\rho'$. To check the normalization, integrate the
radial equation across the source. With $x=p\rho'$,
\[
 \begin{aligned}
 -[\rho\,\partial_\rho H_{l,c}]_{\rho'^-}^{\rho'^+}
 &=-x[I_l(x)K_l'(x)-I_l'(x)K_l(x)]\\
 &=1.
 \end{aligned}
\]
The term proportional to $\alpha_{l,c}$ is smooth across the
source; the remaining Wronskian is $-1/x$.
Primes on Bessel functions denote argument derivatives.
The coefficient $\alpha_{l,c}$ contains the dependence on
the exterior geometry and the wall.

To determine it, first choose the exterior solution satisfying
the Dirichlet condition. The angular term $c^2m^2/r^2$ gives
Bessel order $cl$, so a convenient solution vanishing at
$r=cB$ is
\begin{equation}
 v(r)=K_{cl}(pr)-\frac{K_{cl}(pcB)}{I_{cl}(pcB)}I_{cl}(pr).
\end{equation}
Its effect on the interior is encoded by the logarithmic
derivative $\Lambda=v'(cR)/v(cR)$, where $v'$ denotes a
derivative with respect to $r$.
Both radial metric coefficients are unity, so derivatives
with respect to $\rho$ and $r$ are normal derivatives directed
towards increasing proper radius.
Writing
$w(\rho)=K_l(p\rho)+\alpha_{l,c}(p)I_l(p\rho)$
and its exterior continuation as $A v(r)$, the matching
conditions give $w(R)=A v(cR)$ and $w'(R)=A v'(cR)$.
Eliminating the arbitrary amplitude $A$ leaves the effective
boundary condition $w'(R)=\Lambda w(R)$. Solving it gives
\begin{equation}
 \alpha_{l,c}(p)=
 \frac{\Lambda K_l(pR)-pK_l'(pR)}
      {pI_l'(pR)-\Lambda I_l(pR)}.
 \label{eq:reflection}
\end{equation}
For $c=1$, the interior solution extends to the wall without
an interface, and $w(B)=0$ gives
$\alpha_{l,1}(p)=-K_l(pB)/I_l(pB)$.

\subsection{Static coefficient}

The free term $I_l(p\rho_<)K_l(p\rho_>)$ is common to both
geometries. Subtracting at separated points cancels it mode by
mode, removing the common short-distance singularity before
coincidence is taken. With
$\delta_c\alpha_l=\alpha_{l,c}-\alpha_{l,1}$, the result is
\begin{align}
 g_\kappa(\mathbf x,\mathbf x')={}&
 \frac{1}{(2\pi)^2}\sum_{m\in\mathbb Z}\int_{\mathbb R}dk\,
 e^{ik\Delta z+im\Delta\phi}\nonumber\\[-2pt]
 &{}\times\delta_c\alpha_l(p)I_l(p\rho)I_l(p\rho').
 \label{eq:relative-kernel}
\end{align}
Setting $\kappa=0$ gives $p=|k|$.
At coincidence, folding the even $k$ integral onto $k>0$
supplies a factor of two, while pairing the angular modes
$m$ and $-m$ gives the multiplicity $d_l=2-\delta_{l0}$. Hence
\begin{equation}
 \delta_cb(\rho)=\frac{1}{2\pi^2}\sum_{l=0}^{\infty}d_l
 \int_0^\infty dk\,\delta_c\alpha_l(k)I_l(k\rho)^2.
 \label{eq:static-integral}
\end{equation}
The endpoint $p=0$ is understood as the limit of the combined
relative expression. Replacing $\delta_c\alpha_l$ with
$\alpha_{l,c}$ in Eq.~\eqref{eq:static-integral} gives $b_c$
relative to unbounded flat space.

At the axis, only the $l=0$ term contributes to
Eq.~\eqref{eq:static-integral}, since $I_l(0)=\delta_{l0}$.
By Eq.~\eqref{eq:polarization}, the dimensionless coefficient
$R_1\delta_cb(0)$ is the high-temperature slope of
$R_1^2\mathcal P_c(T)$ with respect to $TR_1$, the variables
used in Fig.~\ref{fig:thermal-polarization-contrast}. For $R_2/R_1=5$, Eq.~\eqref{eq:static-integral} gives
$0.023226$, $0.038478$, $0.049940$, and $0.059156$ for
$c=2,3,4,5$, respectively. The secant slopes between $TR_1=5$
and $10$, computed directly from
Eqs.~\eqref{eq:vacuum_polarization_final} and~\eqref{eq:polarization-contrast-def},
agree with these values to all digits shown.}

\end{document}